%% file: main.tex
\documentclass[letterpaper,journal]{IEEEtran}
\usepackage{amsmath}
\usepackage{amssymb}
\usepackage{amsthm}
\usepackage{times}
\usepackage[T1]{fontenc}
\usepackage{graphicx}
\usepackage{placeins}
\usepackage{float}
\usepackage[colorlinks=true,allcolors=blue]{hyperref}
\usepackage{booktabs}
\usepackage{array}
\usepackage{makecell}
\usepackage{pifont}
\usepackage{multirow}
\usepackage{tabularx}
\usepackage[protrusion=true,expansion=true]{microtype}
\usepackage[table]{xcolor}
\usepackage{enumitem,etoolbox}
\usepackage{needspace}
\usepackage{xurl}
\usepackage{balance}
\hypersetup{
  pdftitle={KVStripe: Load-Balanced Execution of Decode Attention in LLM Serving},
  pdfauthor={Hailiang Zhao, Xianliang Chen, Zenong Ye, Qianchen Ding, Peng Chen, Xinkui Zhao, Wenguan Wang, Jianwei Yin, and Shuiguang Deng}
}
\graphicspath{{figures/}}

\DeclareFontShape{T1}{ptm}{m}{scit}{<-> ssub * ptm/m/sc}{}

\setlist{nosep}
\renewcommand{\arraystretch}{1.08}
\floatstyle{ruled}
\newfloat{algo}{tbp}{loa}
\floatname{algo}{Algorithm}
\theoremstyle{definition}
\newtheorem{theorem}{Theorem}
\newtheorem{proposition}{Proposition}
\newcounter{alin}
\newcommand{\alreset}{\setcounter{alin}{0}}
\newcommand{\al}{\refstepcounter{alin}\makebox[1.4em][r]{\scriptsize\thealin:}\ }
\newcommand{\kw}[1]{\textbf{#1}}

\newcommand{\ttft}{\mathrm{TTFT}}
\newcommand{\tpot}{\mathrm{TPOT}}
\newcommand{\gp}{\mathrm{GP}}
\DeclareRobustCommand{\stpn}[1]{\raisebox{-0.12ex}{\small\ding{\numexpr181+#1\relax}}}
\newcommand{\sys}{KVStripe}

\input{table-style}
\input{service-attainment-rows}

\begin{document}
\fussy
\tolerance=2000
\hyphenpenalty=200
\frenchspacing
\bstctlcite{IEEEtran:BSTcontrol}

\title{KVStripe: Load-Balanced Execution of\\ Decode Attention in LLM Serving}

\author{Hailiang Zhao, Xianliang Chen, Zenong Ye, Qianchen Ding, Peng Chen,\\
Xinkui Zhao, Wenguan Wang, Jianwei Yin, and Shuiguang Deng%
\thanks{H. Zhao, X. Chen, Z. Ye, Q. Ding, and X. Zhao are with the School of Software Technology, Zhejiang University, Ningbo 315048, China (e-mail: hliangzhao@zju.edu.cn; xianliangchen@zju.edu.cn; yezenong@zju.edu.cn; dingqianchen@zju.edu.cn; zhaoxinkui@zju.edu.cn).}%
\thanks{P. Chen, W. Wang, J. Yin, and S. Deng are with the College of Computer Science and Technology, Zhejiang University, Hangzhou 310027, China (e-mail: pgchen@zju.edu.cn; wenguanwang.ai@gmail.com; zjuyjw@zju.edu.cn; dengsg@zju.edu.cn).}%
}

\maketitle

\begin{abstract}
Each decode step advances every active request by one token, yet its attention tasks read histories that differ by more than an order of magnitude. Splitting a long history into ranges balances the work, but it also forces the serving worker to materialize partial results, reduce them, and deliver the output in the layout the engine expects. These realization costs grow with the number of pieces, so a split that shortens the largest task can still slow the service. We present KVStripe, a worker-level execution interface that publishes one per-step range map through the engine's graph runtime and resolves it against the engine's KV address map at every layer. We show that, at fixed merge parallelism, a common page limit is optimal for any proxy cost nondecreasing in the largest piece, the task count, and the merge fan-in, which reduces planning to a binary search and keeps the plan independent of the backend. Holding the plan fixed isolates the execution choices that matter: on C550, writing directly into the caller's output layout raises 40\,ms goodput by 10.08\% and 10.19\%, comparable to the allocation rule's own gain, and reusing the physical page index adds 3.88\% and 3.37\%. Across SGLang/FlashInfer on H20, vLLM-Ascend on 910C, and vLLM on C550, matched replays raise goodput by 2.97-4.24\%, 3.92-4.19\%, and 11.94-12.11\% at 1\,s and 40\,ms targets. On a separate C550 window, the arrival-rate bracket for 90\% attainment moves from $[0.325,0.35)\times$ to $[0.475,0.50)\times$ and its TPOT deadline falls from about 42 to 20\,ms. A fixed four-group worker captures the gain of online selection, and instrumented replays show that earlier completions change later forward sizes and counts.
\end{abstract}


\section{Introduction}
\label{sec:intro}

\begin{figure}[!t]
\centering
\includegraphics[width=\columnwidth]{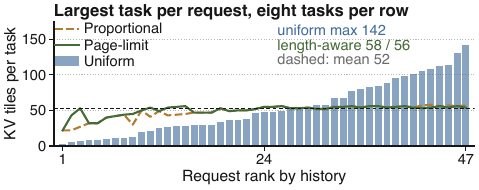}
\caption{Largest attention task per request in one reconstructed decode state (47 rows, eight task slots per row, 16-token tiles). Uniform splitting reads 142 tiles at the longest row; proportional and page-limit allocation reduce the maximum to 58 and 56 with the same budget and history coverage. The dashed line marks the mean of 52. The state reconstructs token progress from client events and omits graph padding.}
\label{fig:skew}
\end{figure}

Large language model (LLM) serving systems process inference one iteration at a
time. At each decode step, the scheduler selects the requests that advance
together~\cite{yu2022orca,kwon2023pagedattention}; the model appends one
key-value (KV) entry per active row, and attention reads the cached history of
that row. The work behind a batch is uneven: requests carry different input and
output lengths, and prefix sharing distributes cached history unevenly across
rows. In a decode state reconstructed from a public coding trace, 47 active
histories range from 345 to 18{,}056 tokens, so the largest uniform attention task
reads 142 KV tiles against a mean of 52 (Fig.~\ref{fig:skew}). Across 6{,}514
reconstructed multi-row states, the largest uniform task is $2.70\times$ the mean
at the median and $3.07\times$ at the 90th percentile. A batch therefore finishes
with much of its attention capacity idle while one row sets the step latency.

\begin{figure*}[!t]
\centering
\includegraphics[width=\textwidth]{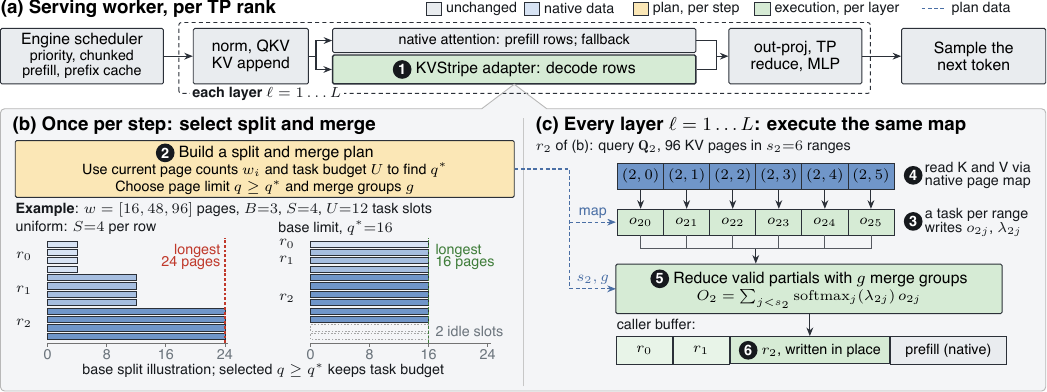}
\caption{\sys{} at the worker interface. The adapter \stpn{1} receives the decode rows selected by the engine. Once per step, a plan \stpn{2} identifies ranges and merge groups for all layers. In the example, the largest task drops from 24 pages under uniform splitting to 16 at the minimum feasible page limit. An executor evaluates the ranges \stpn{3}, follows the native page map \stpn{4}, reduces the partials \stpn{5}, and returns the caller's decode slice \stpn{6}; this example writes directly into the slice.}
\label{fig:overview}
\end{figure*}

The standard remedy is to shorten the largest tasks by splitting each KV history
into ranges and combining partial attention results~\cite{dao2023flashdecoding}.
FlashInfer prepares a length-aware plan once per step, shares it across layers
through a fixed CUDA Graph workspace, and supplies a page-limit rule that bounds
the largest piece~\cite{ye2025flashinfer}. These mechanisms decide how to divide
the work. A serving worker also has to realize the division: it must reduce the
partial vectors and log normalizers, deliver the merged output in the layout that
the next projection consumes, and resolve every layer's ranges against a paged KV
map whose addresses a captured graph may have fixed. These realization costs grow
with the number of pieces and do not appear in the largest-task objective. A plan
that shortens the largest task can therefore deliver less service time, or none
at all.

Consider a decode batch of 47 rows with eight task slots per row
(Fig.~\ref{fig:skew}). Uniform splitting gives every row eight tasks and leaves
142 tiles in the longest task. Proportional allocation spends the budget in
proportion to length, and page-limit allocation cuts each row into ranges of at
most $q$ pages; both reduce the largest task to 58 and 56 tiles with the same
budget and history coverage. The tighter maximum also changes the reduction.
Suppose two rows hold 128 pages each and the step has 16 slots: page limits of 16
and 32 pages assign eight and four pieces per row. Both plans read the same 256
pages, but the coarser plan exposes half as many partials and halves the merge
fan-in. The planner therefore trades the largest piece against the task count and
the merge fan-in, and the worker's execution determines how much each trade costs.

Prior work studies the parts of this problem in isolation. Flash-Decoding splits
KV history and merges normalized partials~\cite{dao2023flashdecoding}; FlashInfer
supplies reusable plans and variable-length reduction under CUDA
Graphs~\cite{ye2025flashinfer}; LeanAttention and HPC-Ops balance tile work inside
decode kernels~\cite{sanovar2025leanattention,hpcops2026}; PackInfer consolidates
KV access~\cite{ning2026packinfer}; FlashMLA and ThunderMLA specialize latent
attention~\cite{deepseek2025flashmla,spector2025thundermla}; and POD-Attention
overlaps prefill and decode~\cite{kamath2025pod}. Serving systems decide which
rows enter a step and when they
advance~\cite{yu2022orca,kwon2023pagedattention,agrawal2024sarathi,deepseek2026deepinfer}.
What remains open is the worker contract that carries one plan through an engine's
cache layout and graph runtime, and the measurement of which realization choices
the service actually rewards.

We present KVStripe, a worker-level execution interface for balanced decode
attention. The engine keeps its scheduler, KV address map, and prefill path; an
adapter receives the selected decode rows, their visible lengths, and a native
address map; and a per-step plan assigns each row a set of logical ranges, partial
slots, and merge groups (Fig.~\ref{fig:overview}). The adapter publishes the map
through the graph runtime, every layer resolves the same logical ranges against
its own K and V tensors, and an executor reduces the partials and writes the
decoded slice in the caller's layout. We show that a common page limit contains
an optimum for any proxy cost nondecreasing in the largest piece, task count, and
merge fan-in (Theorem~\ref{thm:dominance}), which turns planning into a binary
search and keeps the plan independent of the backend. We also state a condition
under which a fixed merge setting dominates online selection
(Proposition~\ref{prop:fixed-merge}).

Our main contributions are as follows.
\begin{itemize}
\item We prove a dominance reduction for partition planning. At a fixed merge
setting, a common page limit optimizes every proxy cost nondecreasing in the
floored largest piece, task count, and merge fan-in (Theorem~\ref{thm:dominance});
the proof reduces an arbitrary feasible split to a no-worse common-limit plan.
The reduction yields exact breakpoints and makes the planner portable across
backends.
\item We define a worker contract that publishes one range map and reuses it across
layers, and we identify three realization costs that the split changes: partial
reduction, output writeback, and KV addressing. With the plan fixed on C550,
direct writeback raises 40\,ms goodput by 10.08\% and 10.19\%, comparable to the
allocation rule's own gain, and page-index reuse adds 3.88\% and 3.37\%.
\item We give a sufficient condition for a fixed merge setting to dominate every
menu action (Proposition~\ref{prop:fixed-merge}), accounting for prediction error
and planning time. In complete replays, four fixed merge groups capture the online
worker's gain within repeat variation.
\item We integrate the contract with SGLang/FlashInfer on H20, vLLM-Ascend with
XliteGraph on 910C, and vLLM with MetaX attention on C550, and compare complete
replays in both orders. At 1\,s first-token and 40\,ms per-token targets, KVStripe
raises goodput by 2.97-4.24\%, 3.92-4.19\%, and 11.94-12.11\% over the
corresponding references.
\end{itemize}

The organization of this paper is as follows. Section~\ref{sec:related} reviews
related work, Section~\ref{sec:motivation} formulates the execution problem,
Section~\ref{sec:design} presents the KVStripe design, Section~\ref{sec:impl}
describes the three backend integrations, and Section~\ref{sec:eval} reports the
evaluation.

\section{Related Work}
\label{sec:related}

\subsection{Decode Attention Execution}

Flash-Decoding splits KV history and merges normalized
partials~\cite{dao2023flashdecoding}. FlashInfer supplies reusable length-aware
plans, a page-limit planner, and variable-length reduction under CUDA
Graphs~\cite{ye2025flashinfer}. LeanAttention and HPC-Ops balance tile work inside
decode kernels~\cite{sanovar2025leanattention,hpcops2026}; PackInfer consolidates
KV access~\cite{ning2026packinfer}; FlashMLA and ThunderMLA specialize latent
attention~\cite{deepseek2025flashmla,spector2025thundermla}; and POD-Attention
overlaps prefill and decode~\cite{kamath2025pod}. These mechanisms change the unit
or placement of attention work. We take FlashInfer's plan family as given and ask
how a serving worker realizes a chosen partition inside an existing engine, which
realization choices the service rewards, and when a fixed setting is enough.

\subsection{Serving Systems and Scheduling}

Orca schedules iterations at request granularity~\cite{yu2022orca}. PagedAttention
and RadixAttention manage KV storage and reuse~\cite{kwon2023pagedattention,zheng2024sglang}.
Chunked prefill, phase concurrency, and disaggregation shape batch composition
and execution order~\cite{agrawal2024sarathi,zhong2024distserve,gao2025duetserve,shi2025nexus,hong2025semipd};
recent work orders decode rows~\cite{deepseek2026deepinfer} or changes the number
of tokens per step~\cite{marzollo2026sssd,li2026adaserve}. KVStripe takes the
resulting rows as input and does not schedule requests.

\subsection{Execution Interfaces and Graph Runtimes}

CUDA Graphs, ACLGraph, and XliteGraph capture launch sequences and fix
addresses~\cite{xlitegraph}, which makes plan publication part of the execution
interface rather than an implementation detail. FlashInfer's paged CUDA path
provides a caller output tensor and shared K/V
addressing~\cite{flashinferCudaDecode}, and our C550 executor builds on those
primitives. Unlike a kernel-level optimization, the contract in this paper is
deliberately small: the same logical map is published by a device plan, a
host-built update, or a captured block. The plan family and the graph primitives
are prior work; the dominance reduction, the worker contract, and the fixed-plan
controls are new.

\section{Background and Problem Formulation}
\label{sec:motivation}

\subsection{Decode Attention and Split Execution}

A decode step processes $B$ active rows. Row $i$ has a query vector and a KV
history of $L_i$ visible tokens; with grouped-query attention (GQA), a group of
query heads shares each key and value. The KV cache stores history in fixed-size
pages referenced by a per-request page table, and graph capture fixes the
addresses that the decode kernels read. A native attention kernel that assigns
one task per row serializes the difference between long and short histories even
when the batch has spare parallelism.

Split execution changes the unit of work. Flash-Decoding divides the history into
ranges, computes a partial attention and a log normalizer per range, and combines
the partials with a log-sum-exp reduction~\cite{dao2023flashdecoding}. FlashInfer
prepares a length-aware plan once per step, reuses it across layers through a
fixed workspace, and supports variable-length reduction inside captured CUDA
Graphs~\cite{ye2025flashinfer}. Its planner applies a page limit: each row is cut
into $\lceil w_i/q\rceil$ contiguous ranges of at most $q$ pages for a task budget
$U$, and the smallest feasible limit minimizes the largest
piece~\cite{flashinferplanner}.

What remains with the serving worker is the execution of the plan.
Fig.~\ref{fig:overview} shows the division we adopt. The planner produces logical
ranges and merge groups; the graph runtime carries them to every layer; the
executor resolves ranges through the native page map, reduces partials, and
delivers the output. This division matters because the engine's cache layout and
graph runtime determine what a split costs beyond how much parallelism it exposes.

\subsection{The Partition Trade-off}

Fig.~\ref{fig:skew} makes the imbalance concrete. All three allocations read the
same 47 histories with the same eight task slots per row, so the logical attention
work is identical. Uniform splitting gives every row eight tasks and leaves the
longest task at 142 KV tiles. Proportional allocation divides the budget in
proportion to length, and page-limit allocation cuts each row into ranges of at
most $q$ pages; their largest tasks fall to 58 and 56 tiles.

The price of the tighter maximum is paid in the structure of the reduction.
Suppose two rows have 128 pages each and the step has 16 slots. Limits of 16 and
32 pages assign eight and four pieces per row. Both plans read the same 256 pages
and preserve logical attention work, but the coarser plan exposes half as many
partials and halves the merge fan-in. The planner therefore faces a trade-off
among the largest piece, the number of tasks, and the fan-in of the reduction;
Section~\ref{sec:planning} shows that a common page limit suffices to optimize any
cost monotone in these three quantities. The trade-off also depends on how the
worker realizes the plan, which is the subject of the rest of the paper.

\subsection{Realization Costs and Design Requirements}

The gap between a balanced plan and a faster service is visible in our
measurements. On H20, a complete paged attention graph with a prepared FlashInfer
plan takes 8.54\,ms, while the same graph with a page-limit plan takes
5.53\,ms, about 35\% less (Fig.~\ref{fig:backend-probes}a). On C550, the first
version of our adapter merged into a temporary tensor; letting the same merge
write into the caller's decode slice shortens the attention graph by 2.0-7.0\% on
five fixed shapes. Both differences come from execution choices around the same
partition.

The service also constrains what any worker can gain. In a native H20 replay, 96
of 129 misses violate only the per-token deadline; requests that miss the first
token, or both deadlines, cannot be recovered by faster decode. The population
that a decode improvement can move is a subset of the offered work, and the next
batch determines its size.

These observations give three requirements for a production worker. It must
preserve the engine's KV address space and output layout (R1); keep the realization
cost of any split controllable (R2); and remain correct under graph replay,
tensor-parallel reduction, and changing lengths, with the plan visible to every
layer before any of them consumes it (R3). Section~\ref{sec:design} presents a
contract that meets the three requirements.

\section{KVStripe Design}
\label{sec:design}

\subsection{Worker Contract}
\label{sec:contract}

Fig.~\ref{fig:overview} shows the interface. The engine selects requests for the
next step, reserves slots for new KV entries, and hands its adapter three inputs:
the active decode rows in engine order, the visible KV length of each row, and a
native address map from logical positions to physical KV pages. Padding rows in a
captured batch carry no live KV. A mixed batch also contains prefill rows, which
stay on the engine's prefill attention path. The adapter returns a view of the
decode output in the order the next projection expects; sampling, projection, and
tensor-parallel collectives follow the engine's ordinary path.

Once per decode step, the planner assigns each active row $i$ a set of $s_i$
disjoint contiguous ranges that cover its KV history, and chooses a merge setting
$g$. Slot assignment follows a prefix sum of the split counts: row $i$ owns slots
$[b_i,b_i+s_i)$ with $b_i=\sum_{k<i}s_k$. A captured launch reserves workspace for
the padded batch size and split budget, so the map can be written into addresses
that the graph already reads. Ranges can also be encoded as graph task
parameters. Stream dependencies or graph updates publish the plan before its first
consumer and protect it through the last consumer, which allows the next step to
reuse the captured addresses.

Every layer executes the same logical map against its own K and V tensors. Task
$(i,j)$ translates its range through the native address map, reads K and V, and
writes a normalized partial and a log normalizer to slot $b_i+j$. A merge group
reads the live slots of its rows, combines the partials, and writes the result:
directly into the caller's decode slice when the layouts are compatible, otherwise
through an adapter conversion. Unsupported call shapes fall back to native
attention. The contract preserves the engine's KV address space and output layout
(R1), reserves a known amount of workspace for the partials (R2), and orders
publication against consumers so captured graphs replay correctly (R3).
Scheduling, prefill, and tensor-parallel collectives stay native; the worker owns
only how a selected decode batch executes attention and how its output is
delivered.

The contract requires segmentable call shapes with a native fallback, per-range
log normalizers with a compatible reduction, and workspace reserved at capture
time: 129\,MiB per rank on C550 and 214.5\,MiB on 910C
(Section~\ref{sec:impl}). A worker without captured plans pays publication on
every step; Section~\ref{sec:online} quantifies that cost against a fixed setting.

\begin{figure*}[!t]
\centering
\includegraphics[width=\textwidth]{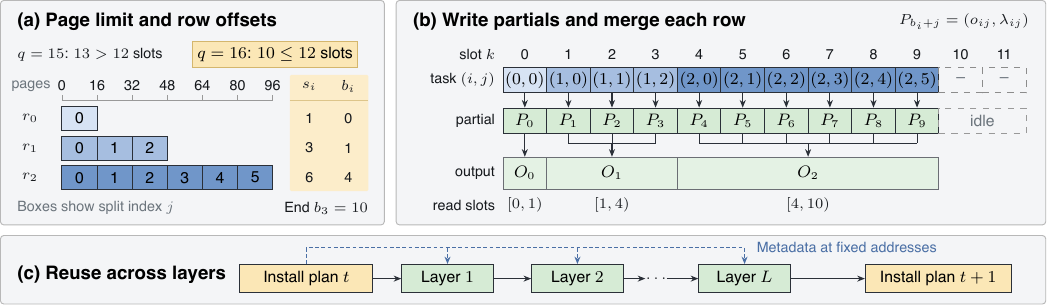}
\caption{Executing the plan from Fig.~\ref{fig:overview}. (a) A 16-page limit fits the three histories into 12 slots; scanning $s_i$ gives start slots $b_i$. (b) $P_k$ holds the partial and log normalizer at slot $k$; task $(i,j)$ writes $P_{b_i+j}$ and each merge reads only its row's live slots, leaving slots 10 and 11 idle. (c) Layers reuse the captured addresses, and the last consumer of plan $t$ finishes before plan $t+1$ is installed.}
\label{fig:alloc}
\end{figure*}

\subsection{Partition Planning}
\label{sec:planning}

An active row with $L_i$ visible tokens has $w_i=\lceil L_i/p\rceil$ pages at page
size $p$. It receives $1\le s_i\le\min(w_i,c)$ tasks under the per-row cap
$c\ge1$; padding receives zero tasks; the total must satisfy $\sum_i s_i\le U$ at
budget $U$ per KV head. A plan cuts each row into contiguous pieces, and a page
limit $q$ caps each piece.

For balanced pieces, the largest piece in row $i$ is $\lceil w_i/s_i\rceil$. Define
the floored largest piece $Q(s)=\max\{q_0,\max_i\lceil w_i/s_i\rceil\}$ with floor
$q_0\ge1$, the task count $K(s)=\sum_i s_i$, and the merge fan-in
$H(s)=\max_i s_i$. For a trial limit $q$, row $i$ needs at least
$s_i(q)=\lceil w_i/q\rceil$ tasks; that many suffice, because contiguous page ranges of at most $q$ pages
always cover the row. The per-row cap is
respected when $q\ge\lceil w_{\max}/c\rceil$. Since $K(s(q))$ is nonincreasing in
$q$, a binary search finds the smallest feasible limit $q^*$, which minimizes $Q$;
this is the page-limit rule of FlashInfer's
planner~\cite{ye2025flashinfer,flashinferplanner}. Algorithm~\ref{alg:alloc} also
builds the task map: cutting at multiples of $q$ gives task $(i,j)$ the pages
$[jq,\min\{(j+1)q,w_i\})$, a prefix scan assigns slots, and pages $[u,v)$ cover
token positions $[pu,\min\{pv,L_i\})$, clipping the last page to the true length.
Search takes $O(B\log(1+w_{\max}))$ work over $B$ rows, followed by the scan and
$K$ task descriptors.

\begin{algo}[!t]
\caption{Finding a feasible page limit and materializing its task map}
\label{alg:alloc}
\small\alreset
\setlength{\parindent}{0pt}\setlength{\parskip}{1pt}
\textit{Input:} current page counts $w_i$, page size $p$, floor $q_0$, cap $c$, budget $U\ge|\{i:w_i>0\}|$\\[2pt]
\al $l\gets\max(q_0,\lceil w_{\max}/c\rceil)$; $h\gets\max(l,w_{\max})$\\
\al \kw{while} $l<h$\\
\al \quad $q\gets\lfloor(l+h)/2\rfloor$\\
\al \quad \kw{if} $\sum_i\lceil w_i/q\rceil>U$ \quad $l\gets q+1$\\
\al \quad \kw{else} \quad $h\gets q$\\
\al $q^*\gets l$; choose a feasible $(q,g)$ with $q\ge q^*$\\
\al $s_i\gets\lceil w_i/q\rceil$; $b\gets\mathrm{exclusive\_scan}(s)$\\
\al partition $[0,w_i)$ into $s_i$ ranges for each $i$\\
\al emit each range and $(i,j)$ at $b_i+j$ for $0\le j<s_i$\\
\al publish the task map, row bounds $b_i,s_i$, and $g$
\end{algo}

In Figs.~\ref{fig:overview} and~\ref{fig:alloc}, the rows have 16, 48, and 96
pages, $U=12$, and uniform splitting uses four tasks per row. Because the 160
pages must fit into 12 slots, some slot holds at least $160/12$ pages. A 15-page
limit needs $2+4+7=13$ slots, which exceeds the budget; 16 pages gives counts
$(1,3,6)$, leaving two idle slots, and the largest piece falls from 24 to 16 pages.

The smallest feasible limit is optimal for the largest piece, but an execution
proxy also charges for the number and aggregation of partials. The common-limit
family still suffices for such costs.

\begin{theorem}[Dominance reduction]
\label{thm:dominance}
For a given batch and a fixed merge group count, let $J(Q,K,H)$ be nondecreasing in
each argument. The common-page-limit plans contain a minimizer of $J$ over all
feasible plans.
\end{theorem}

\noindent\textit{Proof.} Take any feasible split $s$ and set $q=Q(s)$ and
$s'_i=\lceil w_i/q\rceil$. Because $q\ge\lceil w_i/s_i\rceil$ for every row,
rounding up at limit $q$ does not increase any row's count: $s'_i\le s_i$. Hence
$s'$ satisfies the per-row caps and the budget, and $K(s')\le K(s)$ and
$H(s')\le H(s)$. Each piece of $s'$ holds at most $q$ pages by construction, so
$Q(s')\le Q(s)$ with the floor respected. Applying this construction to a
minimizer of $J$ yields a common-limit plan with no larger cost. \hfill$\square$

Beyond minimizing the largest piece, the reduction gives an exact finite search:
the distinct common-limit plans are at most $K(s(q^*))-n+1$, one per breakpoint
where a row's count changes (Appendix~\ref{sec:app-plan}). The deployed C550
selector instead evaluates a fixed menu of nine actions: a limit from
$\{q^*,\lceil1.25q^*\rceil,2q^*\}$ (clamped to the feasible range) crossed with a
group count in $\{1,2,4\}$, scored by a calibrated proxy that charges task count,
largest piece, long pieces, merge-chain length, block overhead, and fan-in.
Coefficients and nonnegative margins are fitted offline and frozen before service,
and the device scans the menu with deterministic tie breaking. Every menu action
is a common-limit plan, so the menu searches inside the family of
Theorem~\ref{thm:dominance}.

\subsection{Realizing a Plan}
\label{sec:execution}

A task returns a partial attention output $o_{ij}$ normalized over its range and a
log normalizer $\lambda_{ij}$ in one score scale across ranges. For one query
head, let $x_{it}$ be the attention logit at position $t$, including the scale and
any mask, and $v_{it}$ its value vector. Over range $R_{ij}$ the kernel computes
\[
\begin{aligned}
Z_{ij}&=\sum_{t\in R_{ij}} e^{x_{it}},\qquad
\lambda_{ij}=\log Z_{ij},\\
o_{ij}&=Z_{ij}^{-1}\sum_{t\in R_{ij}} e^{x_{it}}v_{it}.
\end{aligned}
\]
An empty or fully masked range contributes zero weight. With at least one valid
position, the merge reads the $s_i$ entries written for row $i$ and combines them
as
\begin{equation}
O_i=\frac{\sum_j e^{\lambda_{ij}-m_i}\,o_{ij}}{\sum_j e^{\lambda_{ij}-m_i}},
\quad m_i=\max_j \lambda_{ij}.
\label{eq:merge}
\end{equation}
Subtracting $m_i$ keeps the exponentials at most one. Because the ranges are
disjoint and cover the visible history, Eq.~(\ref{eq:merge}) recovers whole-row
attention in exact arithmetic. Grouped merging applies the same identity within
each subgroup. Floating-point grouping changes the addition order, and precision
conversions round intermediate values; we verify equality or tolerance on
identical inputs for every backend (Section~\ref{sec:impl}).

The first realization choice is where the merge writes its result. A worker can
merge into a temporary tensor and copy the decoded rows, or give the merge a view
of the caller's decode slice. For $B$ returned rows, $h_q$ query heads per rank,
and head dimension $d$, staging a 16-bit output adds $4Bh_qd$ bytes of logical
traffic per layer; this is 224\,KiB for 56 rows with eight 128-dimensional heads.
With partials, slots, and allocation fixed, direct writes shorten the staged
attention graph by 2.0-7.0\% on five fixed shapes, and
Section~\ref{sec:materialization} measures the effect in service.

The second choice is how the merge reduces the partials. The executor can hold its
weights in registers and accumulate in the original FP32 order instead of
materializing a second partial buffer. In the C550 executor, a captured grid of
$4B$ blocks covers four blocks per padded row for the widest action, and the
selected group count decides how many blocks do work. With four groups, blocks
partition the query heads and use multiple warps per head, which shortens the
reduction when the fan-in is large.

The third choice is how the executor addresses the KV pages. Carrying the physical
page index from a K load to the corresponding V load lets one block-table lookup
serve both loads, so the kernel performs one metadata access per page rather than
two. The change is independent of the partition: it reduces address arithmetic
while leaving ranges, slots, and merge groups untouched.

These are execution choices, not allocation choices.
Section~\ref{sec:materialization} measures each with the range map and operands
held fixed, comparing service pairs that differ only in the executor, so the
differences come from realization rather than from a different plan.

\subsection{Fixed versus Adaptive Merge Parallelism}
\label{sec:fixed-merge}

A worker must also choose how much parallelism to give the merge and how coarse a
limit to use. We define two fixed configurations on C550 and one adaptive
configuration. F$^+$ rebuilds the range map at $q^*$ for each batch and uses one
merge group. M rebuilds the same map and uses four groups. C also rebuilds the map
at $q^*$, then evaluates the nine-action menu and may coarsen the limit or change
the group count while reusing the same segmented attention, reduction, and
writeback. One group keeps the reduction serial but launches the fewest blocks;
four groups shorten the reduction on large batches; a coarser limit gives fewer
partials and longer tasks. The best action therefore depends on the batch, which
motivates C. C also pays planning time and prediction error on every step.

\begin{proposition}[When the fixed setting suffices]
\label{prop:fixed-merge}
Fix a batch and a reference action $f$ in the menu. Let $\widehat\Delta(a)$ predict
the execution saving $T(f)-T(a)$ with absolute error bounded by $e(a)$. Let $p(a)$
be the extra critical-path planning time of using $a$ relative to using $f$
directly, with $p(f)\ge0$. A sufficient condition for the fixed setting to cost at
most as much as any online choice is
\[
\widehat\Delta(a)+e(a)\le p(a)\quad\text{for every menu action }a\ne f.
\]
\end{proposition}

\noindent\textit{Proof.} For $a\ne f$, the net saving of choosing $a$ over $f$ is
$T(f)-T(a)-p(a)\le\widehat\Delta(a)+e(a)-p(a)$. For $a=f$ it is $-p(f)\le0$. If the
stated condition holds, no action has a positive net saving, so staying with $f$
is optimal. \hfill$\square$

The condition is sufficient, not necessary: when an action's predicted saving
clears its planning cost plus the prediction-error bound, the lower bound
$\widehat\Delta(a)-e(a)-p(a)$ certifies a gain, and the selector can take it. We
use the condition as an empirical test: the deployed margins come from offline
profiling, and Section~\ref{sec:online} compares C with M on identical batches and
complete replays.

\section{Backend Integration}
\label{sec:impl}

Table~\ref{tab:integration} summarizes three implementations of the worker
contract. They differ in page size, allocation policy, plan publication, and
decode consumer. In all three, the engine keeps its scheduler, request order, and
KV mapping; the adapter owns only the decode attention call and how its output is
delivered. The contract therefore works across graph models: a device plan can be
built on the current stream, a host-built plan can be published through graph task
updates, or a captured device block can install the plan once per step.

\begin{table*}[!t]
\caption{Three integrations of the worker contract with native request order and KV mapping. Theorem~\ref{thm:dominance} applies to the page-limit planners on H20 and C550.}
\label{tab:integration}
\centering\small
\begin{tabularx}{\textwidth}{@{}l
  >{\raggedright\arraybackslash}X
  >{\raggedright\arraybackslash}X
  >{\raggedright\arraybackslash}X@{}}
\toprule
\textbf{Worker} & \textbf{Range allocation} & \textbf{Graph handoff} & \textbf{Decode consumer} \\
\midrule
SGLang on H20 & Common page limit, 16-token pages & First layer builds a device plan per step & Triton reads through the request-to-token table and merges into a decode tensor \\
vLLM-Ascend on 910C & Capped proportional, 128-token pages & Host constructs the map; events order ACLGraph task updates & Fused inference attention produces partials; boundary fusion writes BF16 \\
vLLM on C550 & Common page limit, 16-token pages & Device plan installed once in the captured step & Grouped merge targets the caller's decode slice \\
\bottomrule
\end{tabularx}
\end{table*}

On H20, both paths split KV history and combine normalized partials. Native SGLang
materializes token-level paged indices for FlashInfer's
planner~\cite{sglangFlashInferBackend}, and KVStripe keeps the prefill and
collective paths. At the first decode layer, the adapter copies the lengths to a
persistent device buffer and builds the range map on the current stream. A Triton
task per range and KV head reads SGLang's request-to-token table directly and
reuses each loaded physical index for K and V. The CUDA planner evaluates the
common-limit candidates, and a fused merge reads the selected offsets and counts
with its own launch grid over rows, heads, and output dimensions. This SM90 path
uses BF16 queries, KV, and 16-token pages with FP32 partials and normalizers; a
paged probe checks 20 shapes per TP geometry against an FP32 oracle
(Appendix~\ref{sec:app-impl}).

On 910C, the extension specializes captured pure-decode calls and reads the lengths
from the host-visible forward metadata. With $n$ active rows, it assigns each row
one task and distributes the remaining budget, up to $2n$, in proportion to
length, capped at 16 splits per row. Each range is described by the query row, its
effective KV length, and its slice of the engine's block table. The segmented call
presents the ranges as a batch of single-token queries and returns separate log
normalizers, and a merge gathers the valid partials through the same row-to-slot
map. An ACLGraph wrapper prepares the 128-token page plan once per step, and an
update stream refreshes each layer's captured parameters with events that order
consumption of the new lengths. This worker can segment only through the fused
inference attention interface, so it uses a capped proportional split rather than
the page-limit rule; Theorem~\ref{thm:dominance} therefore applies to the H20 and
C550 planners, not to this one.

Splitting adds a rounding step on 910C because the fused operator returns a
partial per range. In two full-model runs of an earlier deployment, BF16 partials
exceeded tolerance on four of 21{,}528{,}576 elements in each run, and FP32
accumulation passed the gate but ran slower than native on five of six fixed
shapes. We use FP16 partials: two-byte storage is preserved, and normal values
retain 11 significand bits rather than BF16's eight. The model keeps BF16 weights,
while appended K/V and segment queries are cast to FP16; fused attention returns
FP16 partials and FP32 log normalizers, and the merge accumulates in FP32 and
rounds through FP16 on writeback to BF16. The worker meets $0.01+0.02|y|$
tolerance on all 21{,}528{,}576 elements checked against whole-row FP16 and passes
a separate graph-replay check.

On C550, the extension runs on the decode slice of a mixed batch. A captured device
block computes the current plan and writes the slot map, counts, and offsets for
all layers. The budget is $U=BS$, where $B$ includes padded rows and $S$ is the
per-row budget of the native launch heuristic; the native and segmented C550 paths
use BF16 queries and KV. The segmented path supports up to 256 padded rows with the
native GQA geometry, 16-token pages, $q_0=8$, and $c=128$
(Appendix~\ref{sec:app-impl}). The captured merge grid has $4B$ blocks, four per
padded row for the largest action, and the selected group count determines how many
blocks do work. With four groups, blocks divide the query heads and use multiple
warps per head to combine splits. K and V share a physical page index, the merge
writes the caller's contiguous decode slice, and native attention writes the
prefill slice. The worker falls back on unsupported geometries and checks range
coverage and same-input outputs on eligible calls.

The workspace reserves $Uh_q$ vectors of dimension $d$ and as many log normalizers
for $U$ slots and $h_q$ query heads per rank. In the C550 long replay, these
buffers occupy 129\,MiB per rank out of 129.8\,MiB of worker scratch, or 0.33\% of
the 38.25\,GiB KV pool. On 910C, the split and merge path reserves 214.5\,MiB per
rank, about 48 of the 4{,}096 KV blocks at 4.5\,MiB per block. Our replays hold
usable KV slots fixed. A deployment that allocates within a fixed memory ceiling
budgets this workspace alongside the cache; the backends check range coverage,
same-input outputs, and graph replay under changing lengths.

\section{Evaluation}
\label{sec:eval}

We test whether a realized partition improves complete service, which execution
choices account for the gain, whether a fixed merge setting suffices, and how
service capacity moves at a fixed SLO.

\subsection{Protocol and Comparators}
\label{sec:method}

We replay the public Bailian coding trace~\cite{alibabaBailianTrace}, which records
43{,}011 requests over two hours with arrivals, input and output lengths, prefix
block identities, and parent links. Prompts are reconstructed from block IDs, each
block mapping to 16 model token IDs, which preserves prefix sharing; generated
outputs follow the recorded lengths. For $0\le k\le6$, coding window $W_k$ contains
all arrivals in source seconds $[300(k+1),300(k+2))$; a rate of $0.50\times$ offers
a 300-second interval over 600\,s before drain. The long replay joins $W_4$ through
$W_6$ into one 5{,}330-request flow with queue and cache state carried forward. We
also use a reserved second-hour coding window, a 325-request interval from the
Bailian Thinking trace, and two Mooncake windows~\cite{qin2025mooncake}.
Appendix~\ref{sec:app-replay} gives the replay contract and reconstruction rules.

With scheduled arrival $a_i$, first and last output-bearing times $f_i,\ell_i$, and
$o_i>1$ output tokens,
\[
\ttft_i=f_i-a_i,\qquad \tpot_i=(\ell_i-f_i)/(o_i-1).
\]
A request qualifies at per-token deadline $\tau$ if it completes with the intended
input and output counts, meets $\ttft_i\le1$\,s, and meets $\tpot_i\le\tau$;
attainment $A(\tau)$ is the qualifying fraction of the $N$ offered requests, and
goodput $\gp(\tau)$ divides the qualifying count by the replay duration up to the
last terminal outcome, including drain. We report both at $\tau=40$ and 80\,ms.
For each cohort we also compute the tightest per-token deadline that reaches 90\%
attainment at a fixed 1\,s first-token target; rescoring the original streams gives
this deadline and an attainment ceiling, whereas the capacity study varies the
arrival rate and re-executes. Appendix~\ref{sec:app-metrics} defines failure
classes, percentiles, and the deadline and ceiling computations.

Each primary comparison uses Qwen3-8B with BF16 weights at TP4 and the installed
reference for its stack: SGLang 0.5.14 with FlashInfer 0.6.12 on H20, vLLM 0.23
with vLLM-Ascend 0.23.0.post1 on 910C, and vLLM 0.19 with FlashAttention on C550.
Within a pair we hold devices, offered work, arrivals, model, and KV budget fixed,
reset caches after warm-up, and capture graphs in each stack's native
configuration. The matched TP4 KV pools hold 655{,}360 token slots on H20 and
524{,}288 on 910C; the C550 long replay uses 38.25\,GiB per rank, with scratch
allocated outside the pool.

Policies share requests, scheduled arrivals, source rows, and payloads within a
replay. Each pair runs in both orders, and a complete replay is the unit of
replication: we match request identities, then let the engine form each next batch
from the requests still active. We write paired quantities as $a/b$, with $a$ the
first order (reference first) and $b$ the second; count pairs give passes in each
order. Labels are N for native; U, R, and F for uniform, proportional, and
page-limit allocations sharing our executor; F$^+$ and M for the one- and
four-group fixed-merge workers; and C for the menu-selecting worker. In the batch
study, D and E name the staged and caller-owned output paths. Repeat spread, quoted
for central comparisons, is the difference between the two replays of a
configuration.

\subsection{End-to-End Service Gains}
\label{sec:service}

Table~\ref{tab:backend-service} reports complete replays at a 1\,s first-token
target. At 40\,ms per-token, KVStripe raises goodput by 4.24\% and 2.97\% over
SGLang/FlashInfer on H20, by 4.19\% and 3.92\% over XliteGraph decode-only on 910C,
and by 12.11\% and 11.94\% over vLLM/FlashAttention on the C550 long replay. The
80\,ms gains are positive for every primary pair, and the separate C550 $W_0$
replay gains 14.98\% and 15.31\%.

\begin{table*}[!t]
\caption{Complete replays at 1\,s first-token time. The lower block adds H20 sensitivity runs (TP2 marked); the rest use TP4. Arrows run from the reference to \sys{}, with reference-first and candidate-first values separated by a slash. H20 pairs match devices and CPU binding, with separate placements at $0.50\times$ and $0.55\times$. The 910C references share the FP16 candidate cohorts. The C550 $W_0$ and continuous replays use separate vLLM 0.19.0 images. Runs are detailed in Appendix~\ref{sec:app-controls}.}
\label{tab:backend-service}
\centering\small
\setlength{\tabcolsep}{5pt}
\begin{tabularx}{\textwidth}{@{}>{\raggedright\arraybackslash}X l r l r r@{}}
\toprule
\textbf{Reference on device} & \textbf{Replay} & \textbf{Offers} & \textbf{40\,ms passes} & \multicolumn{2}{c}{\textbf{Goodput change}} \\
\cmidrule(l){5-6}
& & & & 40\,ms & 80\,ms \\
\midrule
SGLang/FlashInfer, H20 & $W_4$, $0.50\times$ & 1{,}643 & 1{,}489/1{,}497 $\to$ 1{,}533/1{,}527 & $+4.24/+2.97$\% & $+2.84/+2.14$\% \\
vLLM-Ascend native, 910C & $W_0$, $0.25\times$ & 1{,}335 & 1{,}242/1{,}255 $\to$ 1{,}309/1{,}307 & $+5.43/+4.34$\% & $+0.56/+0.41$\% \\
XliteGraph decode-only, 910C & $W_0$, $0.25\times$ & 1{,}335 & 1{,}255/1{,}258 $\to$ 1{,}309/1{,}307 & $+4.19/+3.92$\% & $+0.12/+0.10$\% \\
XliteGraph full, 910C & $W_0$, $0.25\times$ & 1{,}335 & 1{,}197/1{,}197 $\to$ 1{,}309/1{,}307 & $+8.98/+9.04$\% & $+3.43/+3.15$\% \\
vLLM/FlashAttention, C550 & $W_0$, $0.50\times$ & 1{,}335 & 1{,}194/1{,}193 $\to$ 1{,}315/1{,}317 & $+14.98/+15.31$\% & $+6.25/+6.55$\% \\
vLLM/FlashAttention, C550 & $W_4$-$W_6$, $0.35\times$ & 5{,}330 & 4{,}677/4{,}681 $\to$ 5{,}203/5{,}202 & $+12.11/+11.94$\% & $+1.98/+1.90$\% \\
SGLang/FlashInfer, C550 & $W_4$-$W_6$, $0.35\times$ & 5{,}330 & 4{,}704/4{,}758 $\to$ 5{,}205/5{,}205 & $+11.14/+9.82$\% & $+1.02/+0.76$\% \\
\midrule
SGLang/FlashInfer, H20 & $W_4$, $0.075\times$, TP2 & 1{,}643 & 1{,}470/1{,}476 $\to$ 1{,}477/1{,}474 & $+0.48/-0.13$\% & $+0.48/-0.07$\% \\
SGLang/FlashInfer, H20 & $W_4$, $0.35\times$ & 1{,}643 & 1{,}601/1{,}601 $\to$ 1{,}602/1{,}603 & $+0.07/+0.14$\% & $+0.07/+0.14$\% \\
SGLang/FlashInfer, H20 & $W_4$, $0.55\times$ & 1{,}643 & 969/981 $\to$ 1{,}332/1{,}328 & $+39.75/+37.64$\% & $+8.84/+9.02$\% \\
SGLang/FlashInfer, H20 & Thinking, $0.20\times$ & 325 & 312/311 $\to$ 311/311 & $-0.31/+0.01$\% & $-0.31/+0.01$\% \\
\bottomrule
\end{tabularx}
\end{table*}

The gain comes from shorter per-token latency on every stack rather than from
higher admission. On H20, KVStripe lowers TPOT p90 from 30.2-30.6 to
20.3-20.5\,ms, converts 44 and 30 more passes in the two orders, and shortens the
drain-inclusive replay by 1.23\% and 0.94\%, with goodput varying by less than
0.8\% across repeats. The service gain is bounded by the requests that can move:
at fixed first-token times and completions, recovering every native TPOT-only miss
would add 3.6\% and 3.5\% to passes. On 910C, KVStripe lowers TPOT p90 from 36.1 to
33.4-33.8\,ms and TPOT-only misses from 60/57 to 9/9. The full XliteGraph reference
also accelerates prefill but raises TTFT p90 to near 773\,ms, versus 531-533\,ms
for decode-only; the 4.19\%/3.92\% comparison therefore charges our complete FP16
path against the strongest 40\,ms reference. Appendix~\ref{sec:app-boundary}
reports the same-precision control that isolates segmented execution on the earlier
deployment: 8.38\%/3.45\% over native FP16.

The gains concentrate on requests that miss only the per-token deadline.
Table~\ref{tab:attainment-sensitivity} in the appendix reports deadline sensitivity
and per-request changes. On H20, 910C, and C550, 30, 51, and
487 requests pass in both KVStripe replays and in neither reference replay; of
these, 20, 48, and 433 miss only TPOT in both reference runs. The TPOT deadline for
90\% attainment falls from about 37 to 25\,ms on H20, from 37 to 34\,ms on 910C,
and from 42 to 20\,ms on C550. The first-token and completion ceilings rise by at
most 1.4 points, so the dominant effect is shorter per-token latency, not higher
admission.

The gain tracks the per-token slack in the reference. At light load, few H20
requests miss only TPOT: in $W_4$, native TPOT p90 is about 10\,ms at TP4 and
7\,ms at TP2, with 8/9 and 3/2 misses, and in Thinking native TPOT p90 is about
6.1\,ms while every native miss is at first token. Heavy load leaves more room: at
$0.55\times$ on $W_4$ the reference has 421/404 TPOT-only misses, 351 identities
newly qualify in both orders, and 259 of them missed only TPOT twice; timeouts fall
from 17 to 5, TTFT p90 falls from 1.34-1.35 to 0.96-0.97\,s, and goodput rises by
37.64-39.75\%.

\subsection{Isolating the Allocation Rule}
\label{sec:attribution}

\begin{figure*}[!t]
\centering
\includegraphics[width=\textwidth]{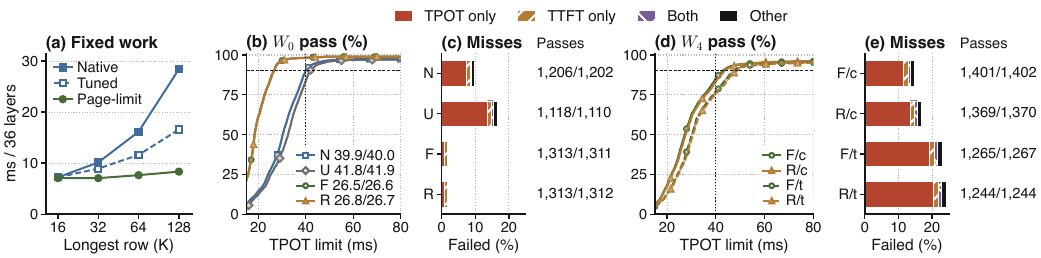}%
\llap{\makebox[\textwidth][l]{\hspace{.052\textwidth}%
  \raisebox{.229\textwidth}[0pt][0pt]{\sffamily\fontsize{7}{8}\selectfont
    (b,d)\quad\rule[.45ex]{8pt}{.65pt}\,First order\quad
    \textcolor{black!58}{\rule[.45ex]{8pt}{.4pt}}\,Reverse order}}}
\caption{Allocation on C550. (a) Fixed work: 16 rows and 262{,}144 history tokens, with separate calibration for the tuned native path. (b-e) TP4 replays at $0.50\times$ on $W_0$ (1{,}335 offers) and $W_4$ (1{,}643). Curves sweep the TPOT deadline at a 1\,s first-token target. In (b), the legend gives the 90\% deadlines in both orders; bars average failure shares at 40\,ms, and adjacent counts give passes in each order. N/U/F/R denote native, uniform, page-limit, and proportional; suffixes c and t denote caller-owned and temporary output.}
\label{fig:attribution}
\end{figure*}

Two experiments separate allocation from execution. In the first, we hold 16 rows
and 262{,}144 history tokens constant and move history into one row
(Fig.~\ref{fig:attribution}a). On one C550, native attention slows from 7.23 to
28.41\,ms across 36 layers as the longest history grows from 16K to 128K tokens; a
separately calibrated native split reaches 16.58\,ms at 128K, while the
length-aware plan takes 7.06-8.34\,ms and wins all eight fresh pairs at every
skewed point. With equal histories the paths differ by 2-4\%. In the second
experiment, every path shares the same executor and differs only in its task map:
N, U, R, and F run in one library on one node, in the order $N,U,F,R,R,F,U,N$.

Uniform splitting makes the tail worse. It raises native's TPOT-only misses from
96/98 to 179/185 and loses 7.84\%/8.19\% goodput, even though it shortens the
average task (Fig.~\ref{fig:attribution}b,c). Allocating by length removes the
penalty: R and F cut TPOT-only misses to 9-10 per replay, and 105 requests pass in
both orders under R while passing in neither native repeat. Against native, R gains
11.61\%/11.92\% in 40\,ms goodput and F gains 11.67\%/11.87\%; at 80\,ms the gains
range from 4.09\% to 4.27\%. Both reach 90\% near 27\,ms compared with 40\,ms for
native, and F changes goodput over R by only $+0.051\%$ and $-0.047\%$. F produces
a smaller largest task on four of five issued shapes, so we use it for the executor
controls.

The split rule interacts with the output path. Crossing F and R with temporary and
caller-owned output separates the planners (Fig.~\ref{fig:attribution}d,e). Direct
output raises goodput by 10.11\%/10.20\% for R and by 10.77\%/10.69\% for F. When
both write directly, F gains 2.34\% in each order with a 0.074\% repeat spread and
qualifies 29 identities that fail in both R runs. The planner difference is real
but about an order of magnitude smaller than the writeback difference, which
motivates fixed-plan controls.

\subsection{The Cost of Realizing a Partition}
\label{sec:materialization}

\begin{figure*}[!t]
\centering
\includegraphics[width=\textwidth]{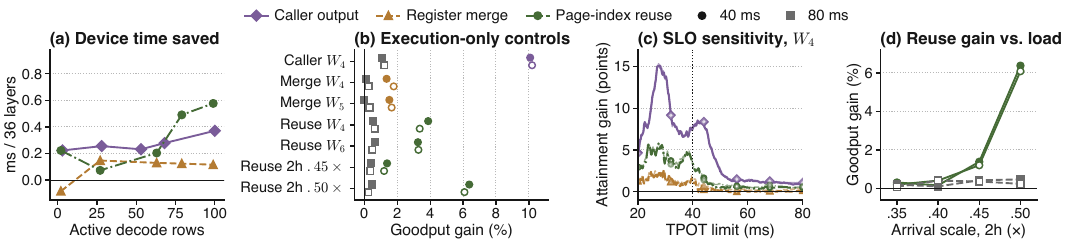}
\caption{Execution changes with the allocation rule held fixed. Caller output uses R; the register merge and page reuse use F. (a) Device-time savings on identical inputs over five $W_4$ shapes. (b) Same-binary goodput gains at $0.50\times$ unless noted; filled and open markers give the two orders. (c) $W_4$ attainment gain as the 40-80\,ms TPOT limit varies, with thin curves for the reverse order. (d) Page-reuse gain by load on the second-hour window.}
\label{fig:exec-service}
\end{figure*}

Fig.~\ref{fig:exec-service} reports three executor changes with the allocation
fixed. Device pairs hold the range map and operands fixed; service pairs hold the
binary, node, and arrivals fixed. The changes are the direct-write merge, the
register merge, and the K/V page-index reuse of Section~\ref{sec:execution}. On
910C we time boundary operations at a fixed map, and on H20 we compare complete
attention graphs (Appendix~\ref{sec:app-boundary}).

Our first adapter merged into a temporary tensor. The caller's decode slice has the
same layout, so the same kernel can write there directly. All 150{,}405{,}120
checked BF16 elements agree bitwise across four ranks. Removing the copy saves
0.223-0.370\,ms across 36 layers on five $W_4$ shapes
(Fig.~\ref{fig:exec-service}a). In a separate $0.50\times$ quartet, direct writeback
gains 10.08\%/10.19\% goodput over our staged path at 40\,ms, with a maximum repeat
spread of 0.40\%, and 1.08\%/1.20\% at 80\,ms. The same 1{,}618 streams complete
identically in all four runs and finish 8.88\%/8.77\% sooner between first and last
token.

With F and caller-owned output fixed, the register merge improves 40\,ms goodput on
$W_4$ by 1.36\%/1.79\% over the same-binary original merge, with a largest repeat
spread of 0.21\%, and by 1.52\%/1.66\% on $W_5$. At 80\,ms the changes range from
$-0.03\%$ to $+0.32\%$: the merge is on the critical path only when the per-token
target is tight.

Carrying the shared physical page index from the key load to the value load saves
0.073-0.577\,ms across 36 layers with the register merge. On $W_4$ at
$0.50\times$, goodput rises by 3.88\%/3.37\% with a 0.56\% repeat spread. In the
$W_4$ sweep, the highest rate passing twice rises from $0.475\times$ to
$0.49\times$. On held-out $W_6$, reuse gains 3.26\%/3.29\% and lowers the TPOT
deadline for 90\% attainment from about 40.1 to 37.7-37.9\,ms. With both maps
reusing page indices, the length-aware map stays faster on all five shapes.

Page reuse pays most where load pushes the service against the per-token limit: on
the second-hour window it adds 0.20-0.31\% goodput at $0.35\times$, where both
configurations serve over 97\% of offers, and 6.09-6.38\% at $0.50\times$
(Fig.~\ref{fig:exec-service}d). On $W_4$, all three interventions improve
attainment most at limits of 25-45\,ms, with gains below two percentage points by
60\,ms (Fig.~\ref{fig:exec-service}c). The realization costs therefore act where the service is latency-limited
(Appendix~\ref{sec:app-controls}).

\subsection{Fixed versus Online Selection}
\label{sec:online}

We compare the four-group fixed worker M with the menu-selecting worker C on the
same binary, dispatch order, and output path. Against the one-group F$^+$, C saves
0.199\,ms per 36 layers on 24 $W_0$ vectors and 0.126\,ms on 36 independent $W_4$
vectors, retaining $q^*$ on every vector; the saving comes from coarsening the
limit. Against four groups, the frozen proxy predicts average best-action savings
of 17 and 30\,$\mu$s before change margins, four groups already minimize the
adjusted score for 2{,}294 of 2{,}608 represented $W_0$ states, and C takes
4.888\,ms versus 4.872\,ms on complete graphs. In the integrated $W_0$ replay (N,
F$^+$, C, C, F$^+$, N), C finishes 3.51/3.63\,s ahead of F$^+$ and raises 40\,ms
goodput by 0.39\%/0.56\%, above the 0.162\% repeat spread.

The fixed setting matches the online selector in complete service. On the
continuous $0.35\times$ replay, C changes goodput over M by $+0.11\%$ and
$-0.10\%$, within M's 0.19\% repeat spread and with zero consistent pass flips; the
$0.475\times$ quartet converts two identities consistently and gains
0.4922\%/0.2456\%, the smaller value inside M's 0.2461\% spread; and the second-hour
differences change sign across orders. A fixed four-group worker therefore captures
the online gain in these workloads, consistent with
Proposition~\ref{prop:fixed-merge}. Appendix~\ref{sec:app-controls} lists the
individual counts and endpoints.

\subsection{From Operator Time to Service Time}
\label{sec:feedback}

A faster worker changes the batches that the engine forms. When a request
completes, its row leaves the batch and can make room for another, so the lengths
presented to attention in later steps change. We instrument the staged and
caller-owned paths with the same allocation rule and offered requests, measuring
the batches the engine issues and the padding used for graph replay
(Fig.~\ref{fig:feedback}).

An independent D/E/E/D quartet samples one forward in sixteen on all four ranks. We
keep samples in which the current and preceding steps each issue one token per
active row (1{,}322/1{,}320 for D and 1{,}468/1{,}451 for E). With direct output,
the share of those steps with at least 65 active rows falls from 33.7\%/34.3\% to
22.7\%/21.9\% (Fig.~\ref{fig:feedback}a), and mean full-forward time on the slowest
rank, including collectives, falls from 16.89/16.88 to 15.64/15.60\,ms. The
instrumented replays gain 10.15\%/9.72\% goodput with a maximum 0.22\% repeat
spread.

We group samples by exact padded row count, total context in 32K-token bins, and
longest context in 4K-token bins. The 76/75 common groups have at least three
samples per worker and retain 89.6\%/88.5\% of D and 87.8\%/87.8\% of E. We
recompute group means at D's frequencies and reweight E's times from $p_D$ to
$p_E$:
\[
\underbrace{\sum_g p_D(g)[t_D(g)-t_E(g)]}_{0.557/0.545\,\mathrm{ms}}
+\underbrace{\sum_g[p_D(g)-p_E(g)]t_E(g)}_{0.575/0.586\,\mathrm{ms}}.
\]
The two terms are comparable (1.132/1.131\,ms in total) and stay positive under
swapped weights and coarser bins (Fig.~\ref{fig:feedback}b). Rows within a bin still
differ in length, page placement, and cache state, so the decomposition describes
the gap rather than assigning it to a single cause. Across all model steps on the
same offers and output budgets, E issues 26{,}426/26{,}432 forwards and D issues
24{,}151/24{,}176 (Fig.~\ref{fig:feedback}c).

A fixed-trajectory estimate undercounts the requests that cross the deadline.
Subtracting a 36-layer saving from each reference TPOT at fixed first-token time
and completion predicts 2-11 entrants for the median shift and 5-24 for the largest
shift, whereas the replays yield 19-129 entrants and 1-5 exits
(Fig.~\ref{fig:feedback}d,e). Measured entrants are 3.8-24.5 times the median-shift
estimate: batch mix and per-step savings change together, and neither alone
predicts the service outcome.

\subsection{Service Capacity at a Fixed SLO}
\label{sec:capacity}

To find the 90\% capacity boundary, we replay the reserved second-hour window at
different rates, requiring at least 1{,}631 of 1{,}812 passes in each order; each
bracket joins a twice-passing rate to a twice-failing rate on the tested grid and
encloses the transition under locally nonincreasing attainment
(Fig.~\ref{fig:restored-capacity}, Table~\ref{tab:restored-capacity}).

\begin{table}[!t]
\caption{Restored-image counts in run order; passes at the 40\,ms and 80\,ms per-token limits. Bold entries pass twice at 40\,ms. M is from the independent C/M/M/C control (C: 1{,}633/1{,}633).}
\label{tab:restored-capacity}
\centering\small
\setlength{\tabcolsep}{2.5pt}
\renewcommand{\arraystretch}{1.03}
\begin{tabular*}{\columnwidth}{@{}l@{\extracolsep{\fill}}rrr@{}}
\toprule
\textbf{Worker} & \textbf{Rate} & \textbf{40\,ms} & \textbf{80\,ms} \\
\midrule
Native & $0.325\times$ & \textbf{1{,}697/1{,}697} & 1{,}774/1{,}773 \\
Native & $0.350\times$ & 1{,}577/1{,}576 & 1{,}757/1{,}755 \\
F$^+$ (1 group) & $0.475\times$ & 1{,}623/1{,}623 & 1{,}728/1{,}728 \\
M (4 groups) & $0.475\times$ & 1{,}625/1{,}629 & 1{,}733/1{,}730 \\
C (online) & $0.475\times$ & \textbf{1{,}633/1{,}631} & 1{,}729/1{,}731 \\
C (online) & $0.500\times$ & 1{,}475/1{,}472 & 1{,}710/1{,}711 \\
\bottomrule
\end{tabular*}
\end{table}

In the original sweep, the one-group F$^+$ worker moves the bracket from
$[0.325,0.35)\times$ to $[0.45,0.475)\times$. At $0.45\times$, its TPOT-only misses
fall from 1{,}297/1{,}293 to 54/55. For the 593 inputs above 8K tokens, passes rise
from 148/148 to 521/519; the other 1{,}219 inputs rise from 242/246 to
1{,}182/1{,}179. Goodput grows from 0.52/0.53 to 2.35/2.34 requests/s. In the
first order, among requests with exact completions and measured TPOT under both
workers, 1{,}307 cross below 40\,ms and none cross above. On the restored image,
native retains its bracket and C reaches $[0.475,0.50)\times$, with one repeat
exactly at the 1{,}631-pass target. In that image at $0.475\times$, one-group F$^+$
falls eight passes short in each order. All restored-image endpoints clear 90\% at
80\,ms.

\subsection{Generality and Boundaries}
\label{sec:transfer}

The gains transfer to other windows and models. At $0.50\times$, R reaches at least
96\% attainment on $W_2$ on both nodes; on held-out $W_6$, F$^+$ reaches 93\% while
native reaches about 10\% (Fig.~\ref{fig:tracelab-sessions}c). Mistral-Small-24B at
TP4 gains 12.18\%/12.78\% with the same per-rank head geometry. Mooncake ToolAgent
stays near 19-20\% attainment; in TTFT-limited Mooncake Conversation, median TPOT
falls by 13.0\%/16.1\% while goodput changes by $-1.74\%$/$+11.68\%$.

Headroom shrinks when the reference already matches the workload. AMD's native
worker splits by length; fixing its planner leaves our paired loads and reduction
at 1.95\%, below our 2\% service gate. On C550, equalizing input lengths at fixed
arrivals and token work brings native attainment to about 99\%, and the 40\,ms
goodput gain falls from 6.56\%/6.38\% to 0.61\%/0.43\%
(Fig.~\ref{fig:tracelab-sessions}a,b); equalization also changes prefill sizes and
priority order. The gain is therefore a property of skewed decode workloads, not of
the executor alone.

The bracket also moves for an independent engine deployment. Official SGLang 0.5.14
uses page-1 tensor-core FlashInfer on the same C550 hardware. We compare complete
deployments, matching priority-bearing payloads and KV capacity while keeping each
engine's scheduler and cache. In separate $W_4$ repeats, SGLang passes at
$0.35\times$ and fails twice at $0.36875\times$; KVStripe passes at $0.50\times$
and fails twice at $0.525\times$. The bracket moves for a complete second engine with its own
scheduler and cache.

Response-dependent sessions and generated outputs behave consistently. TraceLab~\cite{tracelabCoding}
starts 16 sessions and releases each fixed successor prompt after the preceding
response and the recorded tool wait. With matched prompts and output budgets, all
16 hash-sampled sessions and all 15 jointly completed long sessions finish earlier
in both orders, saving medians of 11.6\% and 4.9\%
(Fig.~\ref{fig:tracelab-sessions}d,e). On 542 EvalPlus tasks~\cite{liu2023evalplus}, native and KVStripe
agree on 506 greedy sequences, the HumanEval pass sets match, and MBPP+ changes by
one pass (255 of 378 versus 256).

The contract also exposes where it does not transfer. The matched comparisons use
GQA; on one DeepSeek-V3.1 rank on A3, writing into the value projection's layout
cuts median time by 3.1-5.4\% versus staged across four shapes, while native BF16
stays fastest on each, and the boundary-fusion and precision controls that back
Section~\ref{sec:impl} are reported in Appendix~\ref{sec:app-boundary}. Extending
the contract to latent attention remains future work: the writeback change
transfers, but the split and merge costs need their own measurement.

\subsection{Scope of the Evidence}
\label{sec:scope}

Our measurements cover GQA models on three platforms, five coding windows, one
Thinking window, and two Mooncake workloads. The capacity brackets are conditioned on the tested rates and on locally
nonincreasing attainment; they describe this deployment. The 910C path uses FP16 partials with
an FP32 merge to meet a strict tolerance on a BF16 reference; a deployment that
cannot change precision must verify the split tolerance on its own model. The
online selector searches nine actions with frozen margins.

\section{Discussion}
\label{sec:discussion}

Porting KVStripe needs a split attention operator that returns log normalizers, a
replay-safe way to publish ranges and counts before the first consumer, and a merge
whose output can feed the next operator directly. The page size, allocation
policy, and reduction path can differ, as the three integrations show; the
ownership of state cannot. The engine keeps scheduling, prefill, and collectives,
and the worker keeps only the decode attention call and its output contract.

The results separate two effects that are easy to conflate. Allocating by length is
necessary: uniform splitting loses goodput even though it shortens the average
task, because it lengthens the tail. Allocation alone is not sufficient: with the
plan fixed, changing where the merge writes moves goodput by about as much as the
allocation rule, and reusing one page index per K/V pair moves it further. A worker
that treats these choices as implementation details can spend the allocation gain
on realization. A selector that predicts per-shape savings well enough to clear
planning cost plus error remains open, as does the extension to latent attention
and to models with different GQA geometries.

\section{Conclusion}
\label{sec:conclusion}

In this paper, we studied how a serving worker realizes a balanced decode-attention
plan. We characterized the realization costs that a split introduces, proved that a
common page limit is optimal for any monotone proxy of the largest piece, task
count, and merge fan-in (Theorem~\ref{thm:dominance}), and presented KVStripe, a
worker contract that publishes one plan through the engine's graph runtime. With
the plan fixed, direct writeback contributes a service gain comparable to the
allocation rule, and register reduction and K/V page-index reuse add further gains.
Across three backends and matched complete replays, KVStripe raises goodput at a
1\,s/40\,ms target by 2.97-4.24\% on H20, 3.92-4.19\% on 910C, and 11.94-12.11\% on
C550, moves the 90\% capacity bracket from $[0.325,0.35)\times$ to
$[0.475,0.50)\times$, and tightens the TPOT deadline for 90\% attainment from about
42 to 20\,ms. A fixed four-group worker captures most of the online gain, which suggests that
realization matters more than re-planning. Extending the contract to latent attention and to other
graph runtimes is left as future work.

\balance
\FloatBarrier
\bibliographystyle{IEEEtran}
\bibliography{references}
\clearpage
\appendices
\input{appendix}

\end{document}

%% file: table-style.tex
\newcommand{\TableHead}[1]{\textbf{#1}}
\newcommand{\BestVal}[1]{\textbf{#1}}
\newcommand{\SecondVal}[1]{\underline{#1}}

%% file: service-attainment-rows.tex
\newcommand{\ServiceAttainmentRows}{%
H20 $W_4$, $0.50\times$ & 37.7/36.7 & 24.5/24.9 & 93.9/94.3 & 95.3/95.1 & 30 & 0 \\
910C $W_0$, $0.25\times$ & 37.1/37.2 & 34.0/33.8 & 98.5/98.5 & 98.7/98.6 & 51 & 1 \\
C550 $W_4$-$W_6$, $0.35\times$ & 41.8/41.9 & 20.2/20.2 & 96.9/96.9 & 98.0/98.0 & 487 & 1 \\
H20 $W_4$, $0.55\times$ & -/- & 116.6/137.2 & 84.6/84.3 & 90.7/90.4 & 351 & 17 \\
H20 Thinking, $0.20\times$ & 6.4/6.4 & 6.4/6.4 & 96.0/95.7 & 95.7/95.7 & 0 & 0 \\
}

%% file: appendix.tex
\section{Replay details}
\label{sec:app-replay}

\paragraph{Source and windows.}
The public Bailian prefix-cache release~\cite{alibabaBailianTrace} records anonymous production arrivals, input and output token counts, input block identities, request IDs, and parent-request IDs. Coder and Thinking are source-workload labels. The release does not provide the original code, answer tokens, tool executions, or task outcomes. A block identifies 16 source input tokens after the source service's chat template, so the replay applies no further template. For a source interval $[s,e)$, every row with timestamp $s\le t_i<e$ enters the cohort. At rate multiplier $r$, the scheduled client arrival is $a_i=(t_i-s)/r$, so a 300\,s interval is offered over $300/r$\,s. Rows retain their original order and scaled interarrival gaps. The 180\,s deadline starts at the scheduled arrival and does not extend for client dispatch lateness. Selection never depends on response duration or success. After the final offer, the replay drains until every client reaches a terminal outcome.

Coding window $W_k$, for $0\le k\le6$, contains all arrivals in source seconds $[300(k+1),300(k+2))$. The long replay joins $W_4$--$W_6$ into one 5{,}330-request flow with queue and cache state carried forward. A reserved second-hour window provides the capacity cohort of 1{,}812 offers. The Thinking cohort uses 325 requests from a source interval with much larger output work. Two Mooncake windows~\cite{qin2025mooncake} exercise ToolAgent and Conversation arrivals; the Conversation window is TTFT-limited.

\paragraph{Prompt reconstruction and execution.}
A fixed seed and the block identity deterministically choose a sequence of 16 model token IDs. Selected IDs must survive detokenization and retokenization unchanged, and a collision between distinct block identities is rejected. The same mapping is used across requests and sessions; concatenated blocks are trimmed only to the released input length, so the final block may be partial. The reconstructed token IDs must match the API's input count, which preserves input-to-input prefix identity. Actual prefix-cache hits still depend on admission, placement, eviction, and cache capacity.

Generation uses temperature zero and a fixed seed. The API fixes the requested output count with \texttt{max\_tokens} and disables early end-of-sequence termination with \texttt{ignore\_eos}. Exact completion requires both the intended input count and the intended output count; a timeout with a partial answer contributes zero qualifying goodput. Each later request reconstructs its own released input and does not consume the preceding model answer. Input-to-input sharing is therefore preserved, but sharing between a generated answer and a later prompt is not guaranteed, and parent IDs do not delay child arrivals. This is an open-loop serving workload; TraceLab separately measures response-dependent sessions.

\paragraph{Cohort boundaries.}
Every cohort uses a directed warm-up, a confirmed drain, a native cache reset, and a new empty router cache. Parent links that cross the left window boundary remain in the input record, but their earlier KV state is not restored. Rows whose input plus requested output exceeds the 32{,}768-token limit are still offered to the native API; rejections count as failures, and the replay neither truncates nor drops them.

\paragraph{Client-reconstructed states.}
For one diagnostic we use the first native run of the allocation-control series and sample every 100\,ms. A stream is active between its recorded first and last output; both timestamps must be finite, at least two tokens must be observed, and a state is retained when at least two streams are active. Linear interpolation of the generated-token count between the endpoints, plus the input length, yields 6{,}514 multi-row states. These states illustrate work distribution; they are neither device-issued batches nor independent service repetitions, and they omit graph padding. In them, the largest uniform task is 2.70$\times$ the mean at the median and 3.07$\times$ at the 90th percentile; at the 99th percentile the ratio is 1.13 for proportional allocation and 1.10 for the page-limit rule. The fixed-work and instrumented experiments in Sections~\ref{sec:attribution} and~\ref{sec:feedback} test the effect directly.

\section{Scoring and replication}
\label{sec:app-metrics}

\paragraph{Metrics.}
The main text defines $\ttft_i$, $\tpot_i$, attainment, and goodput. A request misses either deadline independently; misses therefore include per-token violations, first-token violations, and requests that fail both. Timeouts at 180\,s, inexact completions, and requests without measurable latency are grouped as other failures. Latency percentiles use measurable values among exact completions. Goodput divides the qualifying count by the replay duration from origin through the last client terminal outcome, including drain.

\paragraph{Attainment ceiling and 90\% deadline.}
For a cohort, order the TPOTs of exact completions that meet the 1\,s first-token target and have a defined TPOT. If the list contains at least $\lceil0.9N\rceil$ entries, its $\lceil0.9N\rceil$-th value is the smallest per-token deadline at which the cohort reaches 90\%; otherwise no such TPOT deadline exists. The length of the list divided by $N$ is an attainment ceiling at the first-token target. Both quantities rescore the original streams and include every offer. The capacity study instead changes the arrival rate and re-executes complete replays.

\paragraph{Orders and repeats.}
Requests in a stream share the worker and its queues, so a complete replay is the unit of replication. We match request IDs, scheduled arrivals, source rows, and payloads, then run the configurations in both orders. A paired value $a/b$ gives the first order (reference first) and the second order (candidate first); count pairs give passes in each order. The reported repeat spread is the difference between the two measured replays of a configuration. Sampled steps and paired request identities describe behavior within a cohort; they are not independent repetitions.

\section{Deployments and graph capture}
\label{sec:app-deploy}

Each primary comparison uses Qwen3-8B with BF16 weights at TP4. The references are SGLang 0.5.14 with FlashInfer 0.6.12 on H20, vLLM 0.23 with vLLM-Ascend 0.23.0.post1 on 910C, and vLLM 0.19 with FlashAttention on C550. Within a pair we hold devices, offered work, arrivals, model, and KV budget fixed. H20 pairs match devices and CPU binding, with separate placements at $0.50\times$ and $0.55\times$. The matched TP4 KV pools hold 655{,}360 token slots on H20 and 524{,}288 on 910C; the C550 long replay uses 38.25\,GiB per rank, with worker scratch allocated outside the pool. C550 retains input-length priority, ascending decode order, and cache-aware ingress; H20 retains chunked prefill, short-input priority, and prefix caching. Caches are reset after warm-up, and device activity is sampled.

Graph capture follows each stack's native configuration. On H20, both workers use SGLang's full decode CUDA Graphs with the same buckets up to 128 rows and the same piecewise prefill mode. C550 retains vLLM's full decode and piecewise mixed prefill/decode capture in both workers. On 910C, native and \sys{} use ACLGraph with \texttt{FULL\_DECODE\_ONLY} and the same buckets up to 64 rows. The XliteGraph comparisons use those same outer vLLM settings and xLite 0.2.0rc6 (with a Python call-signature adaptation) for decode or for prefill and decode~\cite{xlitegraph}. Timing covers plan installation, graph updates, replay, and output delivery.

\section{Implementation details}
\label{sec:app-impl}

\paragraph{H20.}
The CUDA path uses BF16 queries and KV, 16-token pages, and FP32 partials and normalizers. TP4 and TP2 have 8/2 and 16/4 query/KV heads per rank with head dimension 128. The paged probe checks 20 shapes per geometry against an FP32 oracle. The Triton task reads SGLang's request-to-token table directly, reuses each loaded physical index for K and V, and the fused merge runs its own launch grid over rows, heads, and output dimensions.

\paragraph{C550.}
The captured device block computes and installs the plan once per step. The native and segmented paths use BF16 queries and KV. The segmented path supports $B\le256$, 8 query and 2 KV heads per rank, head dimension 128, 16-token pages, $q_0=8$, and $c=128$; the budget is $U=BS$ with $B$ the padded row bound and $S$ the per-row budget of the native launch heuristic. The captured merge grid has $4B$ blocks; the selected group count determines how many blocks do work, and four groups divide the heads and use multiple warps per head. K and V share a physical page index.

The two C550 planners share the attention, reduction, and output layout and each includes its own planning cost; both pass tolerance on 7{,}380 model calls per rank, and a reference implementation checks the page-limit split vector under graph replay.

\paragraph{910C.}
The extension reads lengths from host-visible forward metadata and distributes a budget of up to $2n$ tasks in proportion to length, capped at 16 splits per row. Each range is represented by the query row, its effective KV length, and its slice of the engine's block table; the segmented call presents the ranges as a batch of single-token queries and returns separate log normalizers. Fused attention returns FP16 partials and FP32 log normalizers; the merge accumulates in FP32 and rounds through FP16 on writeback to BF16. FP16 keeps two-byte storage and retains 11 significand bits for normal values, compared with BF16's eight. The worker meets $0.01+0.02|y|$ tolerance on all 21{,}528{,}576 elements checked against whole-row FP16 and passes a separate graph-replay check. Two full-model runs of an earlier deployment with BF16 partials exceeded tolerance on four of 21{,}528{,}576 elements in each run; FP32 accumulation and outputs passed the same gate but ran slower than native on five of six fixed shapes.

\paragraph{Workspace.}
For $U$ slots and $h_q$ query heads per rank, a dense workspace reserves $Uh_q$ vectors of dimension $d$ and as many log normalizers. On C550 this is 129\,MiB per rank out of 129.8\,MiB of worker scratch, or 0.33\% of the 38.25\,GiB KV pool. On 910C it is 214.5\,MiB per rank, about 48 of the 4{,}096 KV blocks at 4.5\,MiB per block.

\section{Planning details}
\label{sec:app-plan}

\paragraph{Feasibility bounds.}
Let $W=\sum_i w_i$ and $n$ be the number of active rows. The smallest feasible limit satisfies
\[
q^*\ge\max\{q_0,\lceil W/U\rceil,\lceil w_{\max}/c\rceil\},
\]
because $U$ tasks can hold at most $Uq$ pages and the per-row cap bounds the largest piece from below. It also satisfies
\[
q^*\le\max\{q_0,\lceil W/(U-n+1)\rceil,\lceil w_{\max}/c\rceil\},
\]
since at that limit $\sum_i\lceil w_i/q\rceil<W/q+n\le U+1$, so the integer sum is at most $U$.

\paragraph{Breakpoints.}
The dominance reduction yields an exact finite search over common limits. If a row has $s_i>1$ tasks, its count next decreases at $q=\lceil w_i/(s_i-1)\rceil$. All three features $Q$, $K$, and $H$ stay constant between consecutive changes, so an optimizer can jump from $q^*$ to the smallest next breakpoint across rows. Each jump removes at least one task, which bounds the number of candidate plans by $K(s(q^*))-n+1$.

\paragraph{The deployed menu.}
For an action $a=(q,g)$, let $s_i(q)=\lceil w_i/q\rceil$, let $g$ be the number of parallel merge groups, and write $[x]_+=\max(0,x)$. The C550 selector evaluates at most nine actions,
\[
\begin{aligned}
\mathcal A&=\{(q_r,g):\ r\in\{1,5/4,2\},\ g\in\{1,2,4\}\},\\
q_r&=\min\{\max(q_0,w_{\max}),\lceil r q^*\rceil\}.
\end{aligned}
\]
and scores each action with the calibrated score
\[
\begin{aligned}
\widehat J(a)={}&\alpha_K K/M+\alpha_Q Q
       +\alpha_L[Q-\eta W/M]_+\\
       &+\alpha_H\lceil H/g\rceil
       +\alpha_B(g-1)B/M
       +\alpha_T H\,\mathbf{1}_{H>h_0},
\end{aligned}
\]
where the six terms charge task count, largest piece, long pieces, merge-chain length, grouped-block overhead, and a fan-in transition. The deployed policy uses device-parallelism scale $M=104$, fan-in transition $h_0=64$, $\eta=3/4$, and nonnegative coefficients fitted offline from device measurements. The reference action $a_0=(q^*,1)$ carries zero margin; every other action has a frozen nonnegative margin $m(a)$ for a same-limit merge change or a changed limit. The device selects $\arg\min_a\{\widehat J(a)+m(a)\}$ with deterministic tie breaking. Each candidate has $q_r\ge q^*$, so it remains feasible and satisfies $Q(s(q_r))\le2q^*$, $K(s(q_r))\le K(s^*)$, and $H(s(q_r))\le H(s^*)$. Including $a_0$ also keeps the minimax limit in the menu. The scan uses current device metadata and introduces no host readback.

\begin{table*}[!t]
\caption{Deadline sensitivity and consistent changes for selected replays from Table~\ref{tab:backend-service} at 1\,s first-token time; the 910C reference is XliteGraph decode-only. Paired entries follow the same order; dashes mark an unattainable target.}
\label{tab:attainment-sensitivity}
\centering\small
\setlength{\tabcolsep}{8pt}
\begin{tabular*}{\textwidth}{@{}l@{\extracolsep{\fill}}rrrrrr@{}}
\toprule
\textbf{Replay} & \multicolumn{2}{c}{\textbf{90\% TPOT limit (ms)}} &
  \multicolumn{2}{c}{\textbf{Attainment ceiling (\%)}} &
  \multicolumn{2}{c}{\textbf{40\,ms pass changes}} \\
\cmidrule(lr){2-3}\cmidrule(lr){4-5}\cmidrule(l){6-7}
& Reference & \sys{} & Reference & \sys{} & Gains & Losses \\
\midrule
\ServiceAttainmentRows
\bottomrule
\end{tabular*}
\end{table*}

\section{Boundary and precision measurements}
\label{sec:app-boundary}

\begin{figure*}[!t]
\centering
\includegraphics[width=0.90\textwidth]{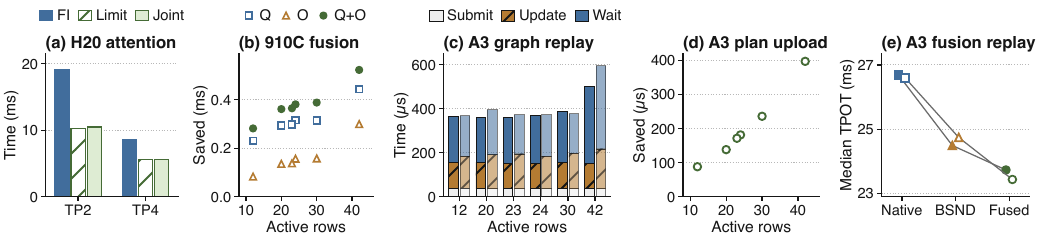}
\caption{Boundary cost and service controls. (a) H20 attention: means of 20 shape medians per TP geometry over 36 layers (FlashInfer 0.6.12, FI). (b) 910C boundary graphs over 36 layers, fusing query gather/cast (Q) and output (O). (c) A3 host-clock means over 32 alternating replays (native FP16 left, segmented right). (d) A3 metadata preparation. (e) A3 $W_0$ at $0.25\times$, median TPOT on 1{,}320 exact completions; marker fill gives orders.}
\label{fig:backend-probes}
\end{figure*}

Fig.~\ref{fig:backend-probes} reports the boundary measurements on H20, 910C, and A3. On H20, the probe times a complete paged attention graph and its service path also changes token lookup and reduction. The prepared FlashInfer plan takes 8.54\,ms at TP4, and the page-limit plan takes 5.53\,ms in the same graph (panel~a); the service result in Section~\ref{sec:service} is bounded by the requests that can move. On 910C, holding FP16 attention and the split map fixed, fusing the gather/cast and output operations saves 0.28-0.52\,ms per 36 layers (panel~b). On A3, FP16 segmentation raises median plan-update time from 108 to 141\,$\mu$s (synchronized 363 to 369\,$\mu$s), while expanding compact descriptors on device cuts metadata bytes by 95.5\% and saves 88-397\,$\mu$s per step (panels c,d).

The A3 fusion control holds the single-token BSND layout (batch, sequence, head, head dimension), the split map, and FP16 attention fixed. Median TPOT on common completions falls from 24.49/24.74 to 23.73/23.43\,ms (panel~e). Fusion changes 40\,ms goodput over unfused BSND by $-0.015\%/+0.591\%$; native BF16 already qualifies over 97\% of offers. Using native BF16 as the reference leaves gains of 0.48\%/0.32\%. In the earlier deployment, a same-precision control isolates segmented execution from the FP16 conversion and reports 8.38\%/3.45\% over native FP16. In a later $0.25\times$ quartet, the fused FP16 port with packed upload gains 4.60\%/3.81\% over native BF16 as TPOT-only misses fall from 66/56 to 10/10.

Table~\ref{tab:mla-rank} reports the writeback control on a latent-attention model. On one DeepSeek-V3.1 rank on A3, writing into the value projection's layout cuts median time by 3.1-5.4\% versus the staged path across four shapes, but native BF16 remains fastest on each. The change preserves the output destination and removes a staging copy; it does not change the split or the merge, and it does not make the segmented path faster than native for this attention variant.

\begin{table}[!t]
\caption{Median time from graph update through value projection ($\mu$s) on one A3 rank with synthetic activations; each 16-row input contains 131{,}072 history tokens.}
\label{tab:mla-rank}
\centering\small
\begin{tabular*}{\columnwidth}{@{}l@{\extracolsep{\fill}}rrr@{}}
\toprule
\TableHead{Attention inputs} & \TableHead{Native} & \TableHead{Staged} & \TableHead{Direct}\\
\midrule
24 rows, trace lengths & \BestVal{402.3} & 437.3 & \SecondVal{420.5}\\
42 rows, trace lengths & \BestVal{616.3} & 655.6 & \SecondVal{635.4}\\
16 rows, equal lengths & \BestVal{382.6} & 418.0 & \SecondVal{400.6}\\
16 rows, longest 65{,}535 tokens & \BestVal{377.9} & 414.3 & \SecondVal{391.9}\\
\bottomrule
\end{tabular*}
\end{table}

\section{Additional service controls}
\label{sec:app-controls}

\paragraph{Deadline sensitivity.}
Table~\ref{tab:attainment-sensitivity} reports, for selected replays, the 90\% TPOT deadline and attainment ceiling in both orders and the number of requests whose 40\,ms outcome changes consistently in one direction. A gain is a request that passes in both \sys{} replays and in neither reference replay; a loss reverses the pattern. The table shows that the shifts concentrate near the deadline and that the first-token and completion ceilings move much less than the TPOT deadline.

\begin{figure*}[!t]
\centering
\includegraphics[width=0.90\textwidth]{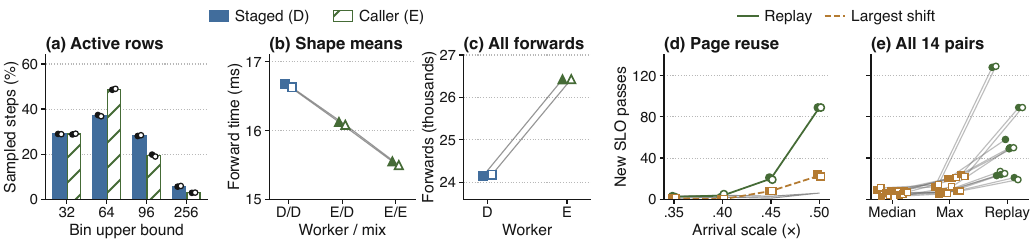}
\caption{Batch feedback and deadline entrants. (a-c) Instrumented $W_4$ replay with R; D is staged output and E is caller-owned output. (a) Adjacent decode steps by active rows. (b) Forward means by worker and shape mix. (c) All forwards per worker. (d) Second-hour page reuse (gray: reference-repeat turnover). (e) Entrants newly meeting 1\,s/40\,ms in 14 paired replays, four from (d). Median and Max shift TPOT by the median and largest sampled shape median at fixed first-token time and completion; marker fill gives order.}
\label{fig:feedback}
\end{figure*}

\paragraph{Batch-dynamics samples.}
The instrumented $W_4$ replay samples one forward in sixteen on all four ranks; Fig.~\ref{fig:feedback} shows the active-row distribution, the forward-time decomposition, the forward counts, and the entrants for the second-hour reuse experiment. Section~\ref{sec:feedback} reports the corresponding numbers.
\begin{figure*}[!t]
\centering
\includegraphics[width=0.90\textwidth]{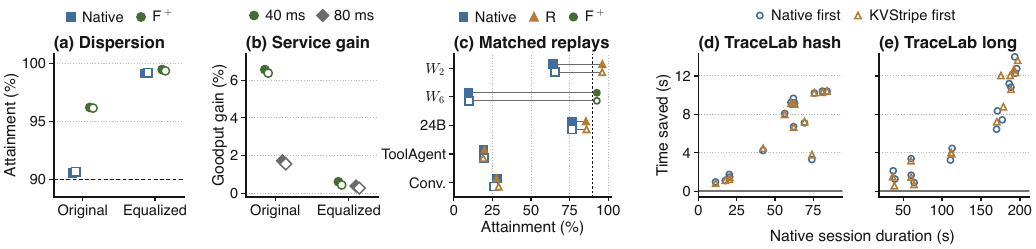}
\caption{Service across lengths, models, and dependent sessions on C550. (a,b) Dispersion control with 1{,}812 offers at $0.25\times$ (1\,s first-token time, 40\,ms per-token limit). (c) Attainment at 1\,s/40\,ms for $W_2$ (two nodes), $W_6$ ($0.50\times$), 24B $W_0$, and Mooncake ToolAgent ($0.25\times$) and Conversation ($0.40\times$). R uses proportional splits, F$^+$ the page limit; marker fill gives orders or nodes. (d,e) Paired TraceLab completion for 16 hash-sampled and 15 long sessions (inputs of at least 65{,}536 tokens).}
\label{fig:tracelab-sessions}
\end{figure*}

\paragraph{Deadline and load details.}
On the common capacity grid, both fixed-merge variants pass at $0.45\times$ and fail at $0.50\times$. On $W_4$, all three executor interventions improve attainment most at limits of 25-45\,ms, with gains below two percentage points by 60\,ms (Fig.~\ref{fig:exec-service}c). As a headroom diagnostic, on the A100 prefix, 40\,ms passes rise from 164/163 to 167/167, while the full native replay has 529 TTFT-only versus 47 TPOT-only misses.

\paragraph{Selecting the H20 operating point.}
For $W_4$, we froze the pilot grid $\{0.475,0.50,0.525\}\times$ and ran native SGLang first. With $P$ passes and $D$ misses due only to TPOT, the rule prefers points where TPOT alone can reach 90\% of the 1{,}643 offers, then points already at it, maximizing $D$. The pilots gave $(1535,31)$, $(1501,54)$, and $(1228,220)$, which selected $0.50\times$ before the matched runs. The matched runs then used fresh placements, so the selection does not reuse the measurement it evaluates.

\paragraph{Fixed-versus-online details.}
The shape sets the scale. On a $W_0$ row with 110 partials, raising the merge from two to four groups takes the graph from 1.701 to 1.417\,ms; on 43 rows with at most 21 partials each, the same change saves only 23\,$\mu$s. In the $W_4$ sweep, the highest rate passing twice rises by 3.2\%, from $0.475\times$ to $0.49\times$, when page reuse is enabled.
In the integrated $W_0$ replay, 118 of 1{,}335 offers qualify in both C replays and miss in both native repeats; C passes 1{,}315/1{,}317 versus 1{,}317 in each F$^+$ repeat. On the continuous $0.35\times$ replay, M and C qualify 5{,}197/5{,}207 and 5{,}203/5{,}202 of 5{,}330 offers; M gains 11.98\%/12.06\% over native and has 22/21 TPOT-only misses, which leaves at most 0.42\%/0.40\% more passes at fixed first-token times and completions. In the independent C/M/M/C quartet at $0.475\times$, C qualifies 1{,}633 in both repeats and M 1{,}625/1{,}629; the extra passes put C over the 1{,}631-pass target in both repeats, and the 80\,ms goodput change is $-0.06\%/+0.17\%$.

\paragraph{Second-hour fixed versus online control.}
At the second-hour $0.45\times$ point, C changes 40\,ms goodput by $+0.235\%/-0.293\%$ against F$^+$ and by $+0.117\%/-0.059\%$ against four groups; both differences change sign across orders. These increments are smaller than the repeat spread of the fixed worker in the long replay, so the online advantage is within run-to-run variation at this scale.

\paragraph{Generality details.}
Fig.~\ref{fig:tracelab-sessions} collects the dispersion control, the matched replays for $W_2$, $W_6$, 24B, and the two Mooncake windows, and the paired TraceLab completion times discussed in Section~\ref{sec:transfer}.

\begin{figure}[!t]
\centering
\includegraphics[width=0.90\columnwidth]{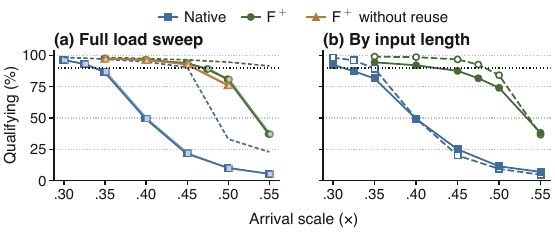}
\caption{C550 capacity on the reserved second-hour window (1{,}812 offers at 1\,s first-token time). (a) Full load sweep over 34 replays; markers show 40\,ms in both orders and dashed lines show 80\,ms in the first order. (b) Attainment at 40\,ms by input length, averaged over both orders (solid above 8K tokens, dashed at most 8K).}
\label{fig:restored-capacity}
\end{figure}

\paragraph{Capacity figure.}
Fig.~\ref{fig:restored-capacity} plots the full load sweep and the attainment by input length for the capacity cohort; Table~\ref{tab:restored-capacity} gives the endpoint counts.

